# Selective Electrostatic Control of Energetic Ions in High-β Magnetic Cusps

Jaeyoung Park

Energy/Matter Conversion Corporation (EMC2), San Diego, CA, USA

Corresponding Author: Jaeyoung Park, jypark@emc2fusion.com

ORCID: Jaeyoung Park (0000-0002-8360-4568)

## Abstract

Inertial electrostatic confinement (IEC) seeks to confine energetic ions for fusion, but Debye shielding severely limits the penetration of externally applied electric fields into dense plasmas. We propose a method to circumvent this limitation in systems where energetic beam ions coexist with a thermal plasma of much lower characteristic energy. Earlier fully kinetic simulations of high-β cusp plasmas showed that a self-consistent ambipolar electric field at the confinement boundary collimates thermal plasma exhaust into narrow channels. Energetic ions, in contrast, undergo gyroradius-scale excursions outside these channels. This natural spatial separation potentially enables selective electrostatic control of energetic ions with reduced shielding by the thermal plasma. Test-particle orbit calculations using the magnetic field of a two-dimensional picket-fence cusp illustrate how an electric ion loss suppressor can redirect escaping energetic ions toward the plasma interior while retaining a central opening for thermal exhaust with minimal applied electric field. These calculations demonstrate the reflection mechanism under prescribed field conditions but do not establish a population-averaged loss fraction. Parametric studies of a beam-driven Polywell neutron source with a warm, dense target plasma indicate that a five- to twentyfold increase in energetic-ion confinement time could substantially enhance neutron output and improve the plasma power balance. These results motivate dedicated experiments and three-dimensional self-consistent simulations of mixed beam–target plasmas.

# I. Introduction

The use of electrostatic fields to accelerate and confine energetic ions has long been recognized as an attractive approach to nuclear fusion. Since the pioneering work of Elmore, Tuck, and Watson and the subsequent development of inertial electrostatic confinement (IEC) devices by Farnsworth and Hirsch [1–3], various schemes have been investigated to control ion motion using electrostatic potential structures. In a conventional gridded IEC device, a large voltage difference is applied between highly transparent electrodes, typically arranged in concentric spherical geometry. The resulting electric field accelerates ions to fusion-relevant energies, while the electrostatic potential structure allows repeated ion transits through the confinement region. The ability to directly control the energy and motion of ions through applied voltages is a particularly attractive feature of this approach and has enabled substantial neutron production rates in steady-state devices. For example, Hirsch reported a steady-state D-T neutron yield of $3 \times 10^9$ n/s with an ion beam current of 10 mA operating with a grid voltage of 150 kV, with the device capable of operation at currents up to 60 mA [3]. More recently, the IEC group at the University of Wisconsin–Madison reported a steady-state D-D neutron yield of $3.8 \times 10^8$ n/s, corresponding to approximately $7.6 \times 10^8$ fusion reactions/s at a cathode current of 98 mA with a grid voltage of 190 kV [4].

However, one of the fundamental difficulties in extending this approach to a practical fusion device for fusion energy or a high-flux neutron source is the shielding of externally applied DC or low-frequency electric fields by the plasma itself. The characteristic length scale of the electrostatic shielding due to the electron response is given by the electron Debye length,

$$\lambda_{De} = \sqrt{\frac{\epsilon_0 k_B T_e}{n_e e^2}} \tag{1}$$

where $\epsilon_0$ is the vacuum permittivity, $k_B$ is the Boltzmann constant, $T_e$ is the electron temperature, $n_e$ is the electron density, and $e$ is the elementary charge. As the plasma density increases at a given electron temperature, the characteristic shielding length decreases, limiting the penetration of externally applied electric fields into the plasma. For example, at an electron density of $1 \times 10^{20}$ $m^{-3}$ and an electron temperature of 1 keV, the electron Debye length is approximately 24 μm, several orders of magnitude smaller than the characteristic dimensions of IEC devices. Consequently, maintaining a large voltage difference between electrodes does not produce the desired electric field distribution within a dense plasma.

Related difficulties have been observed in electron-injected IEC devices, in which ion confinement relies on a virtual cathode formed by an excess electron population. In experiments with a gridded IEC device at Los Alamos National Laboratory, the accumulation of ions produced by ionization of the background neutral gas progressively neutralized the electron space charge, reducing the depth of the virtual cathode and leading to its eventual disappearance on a timescale of approximately 1–5 ms despite the continued application of the grid bias [5,6].

The sensitivity of the virtual cathode lifetime to ion accumulation was sufficiently pronounced that it was subsequently used as a diagnostic for resonant ion motion in the periodically oscillating plasma sphere (POPS) experiments [6]. Emissive-probe measurements in a cylindrical gridded IEC device also confirm that the potential near the biased cathode follows a Debye sheath model [7]. In the WB-8 Polywell device, magnetically insulated grids reduced grid current by more than an order of magnitude, yet the applied potential was confined to thin layers next to the grids, and the potential structure collapsed at plasma densities of order $10^{18}$ $m^{-3}$ [8].

Electrostatic fields have also long been used to reduce plasma losses from open magnetic systems. In electrostatically plugged cusps, biased electrodes in the cusp gaps reflect escaping electrons and confine ions in the resulting potential well, an approach closely related to magnetically insulated IEC grids [9]. In tandem mirrors, electrostatic plug potentials, facilitated by thermal barriers, confine thermal ions [10]. In both schemes, the electric field acts on the thermal plasma; in plugged cusps, it is applied within the plasma loss flow, where electrons shield the applied potential. Keeping this self-shielding drop below about 100 kV requires electron densities in the electrode gap below about $10^{19}$ $m^{-3}$, and plugging experiments have generally operated at densities of $10^{16}$–$10^{18}$ $m^{-3}$ with applied voltages below 10 kV [9]. Cusp magnetic fields have also been used to separate particles by charge and energy for direct energy conversion [11], but only after the particles have left the confinement region.

Debye shielding does not preclude electrostatic control of magnetized plasmas: biased electrodes can modify the plasma potential and flow, typically with potential energies of the order of a few $k_B T_e$ [12,13]. Confining energetic ions whose kinetic energy greatly exceeds the thermal energy of the surrounding plasma, however, requires correspondingly larger potential differences acting on the energetic ions. Sustaining potentials of this magnitude within a dense plasma is difficult, as the experience with plugged cusps and gridded IEC devices illustrates.

In the present work, we propose an alternative approach in which an externally applied electric field is localized in a region accessible to escaping energetic ions but largely separated from the dense thermal plasma. Rather than attempting to establish a macroscopic electric field throughout the confined plasma, the proposed approach exploits differences in the orbital characteristics of thermal plasma and energetic ions near the confinement boundary of a high-$\beta$ magnetic cusp system. The objective is to selectively reflect escaping energetic ions toward the plasma interior while allowing thermal plasma exhaust to proceed with minimal perturbation.

Unlike conventional electrostatic plugging, which seeks to confine the thermal plasma and therefore places electrodes within its loss flow, the present scheme is designed to leave the thermal exhaust unimpeded and act predominantly on energetic ions whose orbits carry them outside the collimated exhaust. The novelty of the approach thus lies in exploiting the natural spatial separation of energetic ions and thermal plasma at the high-$\beta$ cusp boundary to apply electrostatic potential energies far exceeding the characteristic thermal energy, acting selectively on energetic ions outside the dense thermal plasma exhaust.

The present paper introduces this concept and investigates the underlying energetic-ion reflection mechanism through preliminary test-particle orbit calculations under prescribed electromagnetic field conditions. Section II reviews the physics of the high-β cusp boundary and its implications for the spatial separation of thermal plasma and energetic-ion loss trajectories. Section III describes the proposed electric ion loss suppressor configuration and the numerical methodology, including the assumptions and approximations employed in the present calculations. Section IV presents the results of the energetic-ion trajectory calculations with and without the suppressor. Section V illustrates the potential application of the concept to a beam-driven Polywell neutron source. Finally, Section VI summarizes the findings, identifies outstanding physics questions, and discusses testable predictions of the proposed concept.

## II. High-β Cusp Boundary Physics and Spatial Separation of Particle Losses

One of the longstanding questions in magnetic cusp confinement is the characteristic length scale governing plasma losses under high-β conditions. In a high-β magnetic cusp, a dense plasma is confined in the central region, with its thermal pressure comparable to the magnetic pressure at the confinement boundary. The magnetic field is largely expelled from the plasma interior by plasma diamagnetism. A sharp boundary separates the nearly field-free plasma interior from the surrounding magnetic field region, where the plasma pressure is substantially lower. Charged particles travel along approximately rectilinear trajectories within the confined plasma until they encounter the electromagnetic fields at the confinement boundary.

Early theoretical studies of high-β magnetic cusp confinement recognized the importance of ambipolar effects in determining plasma losses [14–16]. Given the large difference between the electron and ion gyroradii, there is no a priori reason for the loss rates of electrons and ions to be equal in the presence of magnetic fields alone. Consequently, it was anticipated that a self-consistent electric field would develop at the confinement boundary to regulate the relative loss rates of electrons and ions and maintain the overall charge balance of the confined plasma. The characteristic length scale governing ambipolar plasma losses was conjectured to lie between the electron and ion gyroradii, with one widely considered candidate being the hybrid gyroradius,

$$\rho_h = \sqrt{\rho_e \rho_i} \tag{2}$$

where $\rho_e$ and $\rho_i$ are the characteristic thermal electron and ion gyroradii, respectively, evaluated at the magnetic field strength at the confinement boundary. Throughout this paper, the characteristic thermal velocity and gyroradius are defined as $\upsilon = \sqrt{k_B T/m}$ and $\rho = \sqrt{k_B T/m}/\omega_c$, respectively, where m is the particle mass, $k_B T$ is the plasma temperature expressed in energy units, and $\omega_c$ is the particle gyrofrequency in rad/s, following the convention used in the simulation-based loss scaling of Ref. 8 and the NRL Plasma Formulary [17]. Previous experimental investigations yielded differing results regarding the characteristic length scale governing plasma losses [18–20], and the detailed electromagnetic structure of the confinement boundary responsible for ambipolar losses remained incompletely understood. Notably, emissive-probe measurements in a low-β picket fence revealed positive potential islands between the field conductors and the plasma that confined ions electrostatically and narrowed the cusp leaks to channels of the order of the hybrid width [21].

To investigate the underlying physics of this boundary, we previously conducted an extensive series of fully kinetic particle-in-cell (PIC) simulations of a high-β magnetic picket-fence configuration using the energy-conserving semi-implicit method (ECsim) [22]. The study systematically examined the equilibrium properties as functions of plasma pressure, ion-to-electron mass ratio, spatial resolution, simulation particle number, and time step. Of particular importance was the ability to resolve electron-gyroradius-scale physics while incorporating the global plasma equilibrium.

A principal finding of this investigation was the formation of a diamagnetic current layer with a characteristic thickness on the order of the electron gyroradius, accompanied by a localized, self-consistent electric field directed toward the plasma interior, which retards outgoing ions. The electric-field layer has a thickness comparable to that of the current layer, approximately one to two electron gyroradii, with the electric field given by $\mathrm{E} \approx k_B T_i \nabla n_i / ne$, where $T_i$ is the ion temperature, $\nabla n_i$ is the ion density gradient at the boundary layer, $n$ is the plasma density, and $e$ is the elementary charge. This boundary layer electric field restricts the gyroradius-scale excursions of thermal ions into the magnetic field region, thereby regulating the relative ion and electron loss rates and maintaining the overall charge balance of the confined plasma. The characteristic potential-energy variation across the boundary layer is on the order of the thermal ion energy, $k_B T_i$, which is comparable to the characteristic thermal electron energy in a plasma with $T_i \approx T_e$.

Figure 1, adapted from Ref. 22, shows the spatial distributions of electron density and ion flow obtained from the picket-fence simulations for four different ion-to-electron mass ratios, $m_i/m_e$ = 1, 16, 64, and 1836. Although the ratio of ion to electron gyroradii increases by a factor of approximately 43 between the equal-mass and physical proton-to-electron mass-ratio cases, the structure of the diamagnetic boundary exhibits relatively little variation. More importantly for the present work, the escaping thermal plasma is concentrated into narrow exhaust streams at the magnetic cusp openings, with transverse dimensions substantially smaller than the characteristic thermal ion gyroradius at large ion-to-electron mass ratios.

The role of the self-consistent electric field in producing these narrow exhaust streams was further examined in Ref. 22 by comparing thermal ion trajectories calculated with and without the electric field obtained from the PIC simulations. In the absence of the boundary layer electric field, thermal ions undergo relatively large excursions into the magnetic field region. Inclusion of the self-consistent electric field substantially restricts these excursions, resulting in collimation of the escaping thermal ions, consistent with the results in Fig. 1. The narrow plasma exhaust streams thus arise from the ambipolar electric field at the high-β cusp boundary.

A subsequent analysis of the plasma loss rates obtained from the ion-mass scan, presented in Ref. 8, found a mass-ratio dependence consistent with hybrid-gyroradius scaling. The normalized loss rate decreases with increasing ion-to-electron mass ratio with a power-law exponent of −0.28, close to the value of −0.25 expected for hybrid-gyroradius scaling, compared with −0.5 and 0 for electron- and ion-gyroradius scaling, respectively, under the same normalization. The decrease in ion flow by a factor of approximately eight between $m_i/m_e = 1$ and $m_i/m_e = 1836$ is also reflected in the scaling factors indicated in Fig. 1. Taken together, these results provide a more concrete physical basis for the earlier conjecture regarding ambipolar plasma losses from high-β magnetic cusps. The electron gyroradius-scale boundary layer electric field, the collimation of thermal plasma exhaust, and the effective hybrid-gyroradius scaling of plasma losses are closely related consequences of the self-consistent electromagnetic structure at the confinement boundary. While the detailed scaling of the thermal plasma loss channel requires further investigation, the finding of particular relevance to the present work is the formation of a highly collimated thermal plasma exhaust with a width substantially narrower than the thermal ion gyroradius.

This feature has an important implication for plasma systems containing two ion populations with substantially different characteristic kinetic energies. The ambipolar electric field develops in response to the charge separation associated with the thermal electron and ion populations, and its potential variation is related to the characteristic thermal plasma energy. While this electric field can substantially modify the trajectories of thermal ions, its influence on energetic ions is expected to diminish when their kinetic energy greatly exceeds the characteristic ambipolar potential energy,

$$E_b \gg Z_b e \Delta\varphi_{amb} \tag{3}$$

where $E_b$ is the kinetic energy of the energetic beam ions, $Z_b$ is their charge state, and $\Delta\varphi_{amb}$ is the magnitude of the characteristic ambipolar potential variation at the confinement boundary, for which the corresponding potential energy $e\Delta\varphi_{amb}$ is on the order of the thermal ion temperature expressed in energy units. This condition is expected to be well satisfied for a beam-driven neutron source with a warm, dense target plasma, for which $E_b/k_BT$ is of order 200 at the beam injection energy (Section V).

Under these conditions, energetic ions are expected to undergo gyroradius-scale excursions into the magnetic field region beyond the spatial extent of the collimated thermal plasma exhaust. The resulting spatial separation is attributable not only to the larger gyroradius of energetic ions but also to the suppression of thermal ion excursions by the self-consistent electric field.

Figure 2 illustrates the proposed particle separation mechanism using the electromagnetic fields obtained from the earlier high-β picket-fence simulations. The logarithmic color map shows the normalized thermal ion density, exhibiting highly collimated plasma exhaust channels, while the white lines represent the magnetic field lines. The yellow solid and cyan dotted curves represent two energetic-ion trajectories with initial launch angles of −14° and +12°, respectively, relative to the outward radial direction. The trajectories are calculated using both the magnetic and electric fields obtained from the PIC simulation, with the energetic-ion kinetic energy chosen to be 40 times the plasma temperature, $E_b/k_BT = 40$, to represent a system containing two distinct ion populations. Despite the presence of the ambipolar electric field, which substantially restricts thermal ion excursions, the energetic ions undergo large transverse excursions outside the narrow thermal exhaust channel and enter regions where the thermal plasma density is substantially lower than that of the confined plasma and of the thermal loss channels. These results illustrate the potential for spatial separation of thermal and energetic-ion loss trajectories, providing the physical basis for the selective electrostatic control of energetic ions proposed in the present work.

A second important consideration is the spatial geometry of plasma loss channels in a three-dimensional high-β magnetic cusp configuration. Although the picket-fence simulations provide valuable information regarding the local physics of the confinement boundary, the axisymmetric configuration produces circumferential line-cusp loss channels. Implementing an electrostatic ion loss suppressor in such a configuration would require an electrode structure along the circumference of each line cusp, making its practical implementation less attractive.

Of particular interest in this regard are the results of our previous three-dimensional PIC simulations of a six-coil polyhedral magnetic cusp configuration, as described in Ref. 8. Figure 3, adapted from Ref. 8, shows the coil configuration and the spatial distributions of ion density and ion loss current density obtained from these simulations. Under high-β conditions, plasma losses are concentrated primarily in fourteen discrete regions associated with the six face centers and eight vertices of the cubic magnetic configuration. Rather than being distributed along extended line cusps, the escaping plasma forms spatially localized, point-cusp-like loss structures.

Due to the computational requirements of fully kinetic three-dimensional simulations, these earlier simulations employed an ion-to-electron mass ratio of unity. Consequently, they do not incorporate the large disparity between electron and ion gyroradii responsible for the ambipolar electric-field collimation observed in the picket-fence simulations. Nevertheless, the three-dimensional simulations provide important information regarding the spatial localization and geometry of plasma loss channels under high-β conditions.

Such a loss geometry is particularly attractive for implementing selective electrostatic control of energetic ions. In contrast to an extended line cusp, a localized point-cusp-like loss channel permits the use of a relatively compact annular electrode structure surrounding the thermal plasma exhaust. An externally applied electric field could then be established primarily in the annular region accessible to energetic ions, while retaining an unobstructed central opening for thermal plasma exhaust.

The proposed concept thus exploits two properties of high-β magnetic cusp confinement identified in earlier kinetic simulations: the collimation of thermal plasma exhaust by the self-consistent ambipolar electric field and the spatial localization of plasma losses in a three-dimensional polyhedral magnetic cusp configuration. The former provides the physical basis for separating thermal and energetic-ion losses, while the latter provides a favorable geometry for implementing selective electrostatic control using compact annular devices.

## III. Electric Ion Loss Suppressor and Test-Particle Calculations

The numerical calculations presented here are intended to illustrate the proposed mechanism of selective electrostatic reflection of energetic ions rather than to quantify the performance of a specific device. The principal assumptions are stated where they enter the model below. The conditions they imply for a practical implementation, in particular a sufficiently low plasma density in the electrostatic reflection region and a thermal exhaust confined within a channel largely free of the suppressor electric field, are discussed in Section VI as open questions for future experiments and simulations.

The magnetic field distribution is taken from an axisymmetric (R, Z) ECsim simulation of a high-β magnetic picket-fence configuration [22–24]. The simulation employed a $He^+$ plasma with a temperature of $k_BT = 73.4$ keV for both ions and electrons and an ion-to-electron mass ratio of $m_i/m_e = 256$, corresponding to a numerical electron mass approximately 28 times greater than the physical electron mass. For this configuration, the gap between adjacent coils is 34.5 cm, and the magnetic field strength at the confinement boundary is approximately 1.2 T. The characteristic thermal ion gyroradius is 4.6 cm and the hybrid gyroradius is approximately 1.2 cm, comparable to the observed thermal exhaust width in Fig. 2. The hybrid gyroradius would be approximately 0.50 cm with the physical electron mass. These estimates employ the thermal velocity, $\upsilon = \sqrt{k_BT/m}$.

The two-dimensional data are used because the previous three-dimensional simulations of Ref. 8 employed an ion-to-electron mass ratio of unity to reduce the computational requirements of fully kinetic three-dimensional simulations and thus did not resolve the ambipolar collimation of thermal plasma exhaust. The relatively high plasma temperature in the picket-fence simulations was also chosen to accelerate the plasma evolution toward the high-β equilibrium state. Nevertheless, the magnetic field distribution provides a representative high-β cusp equilibrium for investigating the proposed mechanism.

The test particles are 200 keV $He^+$ ions, whose maximum gyroradius of approximately 11 cm at 1.2 T is compatible with the 34.5 cm gap between adjacent coils. As a result of this constraint, the energy ratio between the energetic ions and thermal plasma, $E_b/k_BT \approx 2.7$, is significantly smaller than the value of approximately 200 envisioned for a beam-driven Polywell neutron source. At the injection energy in the intended operating regime, the characteristic ambipolar potential energy is expected to be less than 1% of the energetic-ion kinetic energy, whereas it would constitute a substantial fraction of the test-particle energy in the original PIC equilibrium. Unlike the calculations shown in Fig. 2, the present calculations therefore omit the PIC electric field and retain only the magnetic field distribution from the PIC simulation to isolate the effect of the externally applied suppressor electric field on energetic-ion motion.

The proposed suppressor consists of a positively biased high-voltage electrode, a surrounding grounded electrode structure, and electrically insulating material separating the electrodes, as shown in Fig. 4. The configuration leaves a central opening for thermal plasma exhaust while establishing an electrostatic reflection region on either side of the exhaust channel. In the axisymmetric picket-fence configuration, the electrodes extend along the circumferential line cusp, while a similar cross-sectional arrangement forms an annular suppressor for a point-cusp-like loss channel in a three-dimensional high-$\beta$ cusp configuration.

The high-voltage electrode is biased at +220 kV, corresponding to a potential energy 1.1 times the kinetic energy of the singly charged test ions ($E_b$ = 200 keV). The nominal central opening width is approximately 1 cm, with additional calculations performed for widths ranging from 0.5 to 4 cm. The electrostatic potential is obtained by solving the two-dimensional electrostatic equation, $\nabla \cdot (\varepsilon \nabla \varphi) = 0$, using a relative dielectric permittivity of 4.0 for the dielectric insulator and unity elsewhere. The electrode geometry is illustrative and has not been optimized.

To minimize the penetration of the suppressor electric field into the thermal plasma exhaust channel, we propose to utilize the anisotropic electrical conductivity of the magnetized plasma. As discussed by Gueroult et al. [12], effective plasma potential control through magnetically connected electrodes is favored when

$$\tau = \frac{L}{a} \sqrt{\frac{\sigma_\perp}{\sigma_\parallel}} \ll 1 \tag{4}$$

where $\tau$ is the dimensionless parameter characterizing the effectiveness of plasma potential control along a field line, $L$ and $a$ are the characteristic parallel and perpendicular dimensions, and $\sigma_\perp$ and $\sigma_\parallel$ are the perpendicular and parallel plasma conductivities. Recent experiments in the Large Plasma Device at the University of California, Los Angeles, demonstrated substantial control of the plasma potential along magnetic field lines connected to biased end-electrodes over distances of several meters [13]. The results also illustrate the importance of parallel resistive voltage drops and electrode sheath potentials, with the latter being on the order of a few electron temperatures expressed in voltage units under conditions of small parallel current. In the short, warm (0.3–0.6 keV), fully ionized flux tubes envisioned for a beam-driven neutron source as discussed in Section V, parallel resistive voltage drops may be small if sufficient parallel conductivity is maintained and parallel current remains limited. Sheath potentials of a few kilovolts would also be small compared with the suppressor bias.

In the proposed configuration, the grounded electrode surfaces are positioned so that the associated magnetic field lines delineate the electrostatic reflection region from the thermal plasma exhaust channel, as shown in Fig. 4. Residual plasma along these magnetic field lines is assumed to establish approximately equipotential regions, referred to here as virtual grounds. In the numerical model, this is implemented by prescribing zero potential in narrow regions following selected magnetic field lines connected to the grounded structure. The virtual-ground boundary condition represents an idealized limit of effective parallel electrical coupling. The formation of these equipotential regions and their effectiveness in preserving thermal plasma exhaust are not evaluated self-consistently in the present calculations. The high-voltage electrode is positioned so that the field lines terminating on its surface lie outside the collimated thermal exhaust stream (Section II), thereby avoiding direct magnetic field line connection to the dense thermal plasma exhaust. The plasma density on these field lines is assumed to be negligible, a condition that will be discussed further in Section VI.

The energetic-ion trajectories are calculated by integrating the nonrelativistic Lorentz equation of motion using the prescribed PIC magnetic field and the independently calculated suppressor electric field. Although the fields are axisymmetric and represented in two spatial dimensions, all three components of particle velocity are retained, and the orbits are integrated in cylindrical coordinates.

Nine initial particle positions are selected within the confined plasma, with nine launch angles at each position. The launch directions are chosen to sample trajectories leading into the cusp loss channel. The trajectories calculated with and without the suppressor are compared to examine energetic-ion reflection toward the plasma interior, interception by the suppressor structure, and transmission through the central opening, thereby testing whether large-orbit ions can be effectively reflected by the electrostatic barrier despite the presence of a narrow opening with minimal applied electric field for thermal plasma exhaust. Since the launch conditions are selected to investigate loss-bound trajectories, the results characterize the reflection of these selected ions rather than the overall confinement of an energetic-ion population, which would require a full three-dimensional phase-space treatment.

## IV. Results of Test-Particle Calculations

Figure 5 compares representative energetic-ion trajectories calculated without (left column) and with (right column) the electric ion loss suppressor. Three initial particle positions, (R, Z) = (10, 20) cm, (25, 5) cm, and (40, 35) cm, are selected to illustrate the reflection process at different radial and axial locations within the confined plasma. Nine launch angles are examined at each position, with identical initial particle conditions used for the calculations without and with the suppressor. At each position, the launch-angle window is selected so that all nine ions escape through the cusp in the absence of the suppressor (Table I). A trajectory is classified as reflected when it returns to the inner boundary of the domain at R = 5 cm or crosses an axial boundary into the adjacent confinement region, as escaped when it reaches R = 95 cm, and as intercepted when it strikes the suppressor structure.

In the absence of the suppressor, the sampled energetic ions escape through the magnetic cusp, as shown in the left column of Fig. 5. Although the escaping ions pass through the same cusp region, their trajectories exhibit substantial spatial excursions near the confinement boundary as a result of their large gyroradii. This behavior is in contrast to the narrow thermal plasma exhaust observed in the kinetic simulations discussed in Section II.

With the suppressor included, a substantial majority of the sampled energetic ions are redirected toward the plasma interior, as shown in the right column of Fig. 5. Reflection is observed for all three initial particle positions over a broad range of launch angles. The trajectories shown in Figs. 5(b) and 5(d) also illustrate two residual loss mechanisms, namely transmission through the central opening and interception by the suppressor structure, respectively. In Fig. 5(f), all nine sampled energetic ions are reflected toward the plasma interior.

The results for the complete set of 81 initial particle conditions, comprising nine initial positions and nine launch angles at each position, are summarized in Table I. In the absence of the suppressor, all 81 energetic ions escape through the magnetic cusp. For the nominal suppressor configuration with a central opening width of 1 cm, 63 of the 81 ions are reflected toward the plasma interior, while 12 intercept the suppressor structure and 6 escape through the central opening. Interception is expected at the grounded electrode or the dielectric insulator rather than at the high-voltage electrode, which is energetically inaccessible to ions launched from a region at approximately zero potential because the applied bias exceeds their initial kinetic energy per unit charge. Because the launch windows were selected to target the cusp loss channel, these counts are conditional on loss-bound initial conditions and should not be interpreted as a loss fraction for an energetic-ion population.

An important feature of the results is that the ions do not simply encounter a one-dimensional electrostatic barrier and reverse their motion. Rather, the trajectories are shaped by the combined effects of the externally applied electric field and the strongly nonuniform cusp magnetic field. As a result, many of the returning ions follow paths that differ substantially from their incoming trajectories. The calculations illustrate that an electrostatic potential barrier localized outside the thermal plasma exhaust channel can effectively redirect large-orbit energetic ions toward the plasma interior despite the presence of an open escape channel. In addition, the interception of some energetic ions by the suppressor structure and the transmission of others through the central opening suggest opportunities for further improvement through modification of the electrode geometry, position, and applied potential distribution. No attempt was made in this study to optimize these parameters.

To examine the role of the central opening geometry, additional calculations were performed for energetic ions launched from $R = 35$ cm at the center of the cusp exhaust channel, as shown in Fig. 6. Six launch angles from 0° to 10° relative to the outward radial direction were selected to focus on the near-zero-angle loss channel. In this configuration, an ion launched at 0° along the channel axis always passes through the central opening, so this sampling probes the trajectories most susceptible to direct transmission.

Two characteristic radial dimensions are associated with the central opening: the inner radius of the grounded electrode, $R_1$, which defines the physical opening for thermal plasma exhaust, and the inner radius of the high-voltage electrode, $R_2$. The latter is larger than the former to accommodate electrical insulation and provide a grounded electrode surface for establishing the inner virtual-ground region. Consequently, some energetic ions that penetrate inside $R_2$ without being reflected may intercept the suppressor structure rather than pass through the central opening.

Figure 6 shows the calculated trajectories for four combinations of $R_1$ and $R_2$, with the central opening width ($2R_1$) ranging from 0.5 to 4 cm. The insulator thickness is maintained at 0.2 cm, as in the calculations shown in Fig. 5. The difference between $R_2$ and $R_1$ is 0.25 cm in Fig. 6(a) and 0.5 cm in the other three configurations. As expected, the ion launched along the channel axis passes through the opening in all four configurations. For the nominal 1 cm opening, in Fig. 6(b), direct transmission is limited to launch angles up to about 2°, and the ion launched at 4° intercepts the suppressor structure. As the opening width $2R_1$ increases from 0.5 to 1, 2, and 4 cm, the largest sampled launch angle resulting in transmission increases from 0° to 2°, 4°, and 6°, and the number of reflected ions among the five off-axis launches decreases from 4 to 3, 2, and 1. The results also show that energetic-ion interception occurs primarily for trajectories with intermediate launch angles between those resulting in direct transmission and those resulting in electrostatic reflection.

These results illustrate the importance of the collimation of thermal plasma exhaust by the self-consistent ambipolar electric field discussed in Section II, since a narrower thermal exhaust permits the use of a smaller central opening relative to the characteristic gyroradius of the energetic ions. In the simulation used here, the 1 cm opening is comparable to the thermal exhaust width, which is on the order of the hybrid gyroradius: 1.2 cm with the numerical electron mass or 0.50 cm with the physical electron mass, at a plasma temperature of 73.4 keV (Section III). Because the exhaust width scales approximately with the hybrid gyroradius (Section II), whereas the energetic-ion excursions scale with the energetic-ion gyroradius, the ratio of their characteristic scales at fixed species and mass ratio increases approximately as $(E_b/k_BT)^{0.5}$, so the separation between energetic-ion orbits and the exhaust is expected to increase substantially for $E_b/k_BT$ of order 200 in the intended application (Section V), compared with $E_b/k_BT \approx 2.7$ in the present test case. Further reduction in energetic-ion losses may be possible by minimizing the difference between $R_1$ and $R_2$ while satisfying the requirements for electrical insulation and virtual-ground formation. The strong magnetic field in the cusp loss channel, where the suppressor would be placed, may facilitate high-voltage electrode insulation by inhibiting electron transport across the magnetic field.

The transmitted trajectories in Fig. 6(b) suggest a narrow angular acceptance near the channel axis. If this acceptance corresponds to a narrow velocity-space cone in a three-dimensional point-cusp-like loss channel, its velocity-space fraction may be substantially smaller than suggested by the present two-dimensional launch-angle scan. For a loss cone with a small half-angle $\theta_0$, the angular fraction in a two-dimensional velocity plane scales linearly with $\theta_0$, whereas the corresponding solid-angle fraction in three-dimensional velocity space scales as $\theta_0^2$. An illustrative angular acceptance of ±2.5° corresponds to approximately 2.8% of the outward velocity half-plane, whereas a cone with a half-angle of 2.5° occupies only 0.095% of the outward velocity hemisphere, assuming uniform angular distributions. This geometrical consideration suggests an additional potential advantage of implementing an annular electric ion loss suppressor in a three-dimensional point-cusp configuration. In the axisymmetric ring-cusp geometry of the present calculations, the loss channel remains slot-like in three dimensions, so this advantage is specific to point cusps. Quantification of this effect, however, would require particle orbit calculations with sampling of the full three-dimensional velocity space using electromagnetic fields from three-dimensional PIC simulations that resolve the self-consistent ambipolar electric field in high-$\beta$ cusp plasmas.

In summary, the calculations demonstrate that an externally applied electrostatic potential, localized outside the collimated thermal exhaust, can redirect large-orbit energetic ions toward the plasma interior while leaving an open channel for the thermal plasma. These preliminary calculations do not establish the per-encounter reflection probability averaged over a realistic energetic-ion distribution. In Section V, the effect of the suppressor on a beam-driven neutron source, one potential near-term application of the concept, is therefore represented by a plugging factor treated as a parameter in the range of 5 to 20. The underlying assumptions and the steps toward experimental validation are discussed in Section VI.

| Initial R (cm) | Initial Z (cm) | Launch-angle range | Reflected | Intercepted | Escaped | Escaped (no suppressor) |
| --- | --- | --- | --- | --- | --- | --- |
| 10 | 5 | +1° to +17° | 6 | 2 | 1 | 9 |
| 10 | 20 | −12° to +8° | 7 | 0 | 2 | 9 |
| 10 | 35 | −23° to −7° | 7 | 2 | 0 | 9 |
| 25 | 5 | +5° to +21° | 5 | 4 | 0 | 9 |
| 25 | 20 | −15° to +9° | 6 | 1 | 2 | 9 |
| 25 | 35 | −28° to −12° | 9 | 0 | 0 | 9 |
| 40 | 5 | +10° to +30° | 8 | 1 | 0 | 9 |
| 40 | 20 | −20° to +10° | 6 | 2 | 1 | 9 |
| 40 | 35 | −33° to −17° | 9 | 0 | 0 | 9 |
| Total | | | 63 | 12 | 6 | 81 |

**Table I.** Summary of energetic-ion trajectory outcomes with and without the electric ion loss suppressor for nine initial particle positions and nine launch angles at each position. The high-voltage electrode is biased at +220 kV, with a central opening width of 1 cm. The launch-angle windows were selected so that all ions escape in the absence of the suppressor; the counts are therefore conditional on loss-bound initial conditions.

## V. Application to a Beam-Driven Polywell Neutron Source

A beam-driven neutron source is one potential near-term application of the proposed concept. We consider a steady-state Polywell device with a warm, dense tritium-rich target plasma and energetic $D^+$ beam ions whose cusp losses are reduced by the suppressor. Since the attainable plugging factor has not been established, G = 5–20 is treated parametrically. A reference design at 2.0 T and 600 eV, driven by a 10 MW ion beam, is compared with the unsuppressed case (G = 1). Two lower-field operating scenarios are also considered, including a reduced-power experimental configuration.

The confined plasma is taken as a 0.5 m cube (volume V = 0.125 $m^3$ and surface area S = 1.5 $m^2$) formed by six coils on the faces of a cube, following the near-cubic high-β equilibria of Ref. 8 shown in Fig. 3. The density and temperature are assumed uniform in the confined region, with $T_e = T_i = T$, and β ≈ 1 is interpreted as a balance between the volume-averaged plasma pressure and the magnetic pressure at the confinement boundary, where the field is B:

$$(n_e + n_i)k_B T = \frac{B^2}{2\mu_0} \qquad (5)$$

where $n_i$ is the total ion density. The hydrogenic fuel composition is taken to be 95% T and 5% D, the deuterium being sustained by beam fueling, with a fully ionized lithium impurity concentration corresponding to $Z_{\text{eff}}$ = 1.1. At 2.0 T and $k_B T$ = 600 eV, this gives $n_e = 8.4 \times 10^{21}$ $m^{-3}$ and a tritium density of $n_T = 7.6 \times 10^{21}$ $m^{-3}$.

Two power losses are considered for the target plasma: bremsstrahlung radiation [17] and the thermal plasma exhaust through the cusps. The latter is estimated from the loss rate of Ref. 8,

$$P_L = 14\, n \left(\frac{k_B T}{m_T}\right)^{1/2} (2k_B T)\, \pi \langle L^* \rangle^2, \qquad \langle L^* \rangle = 1.5\, (\rho_e \rho_i)^{1/2} \qquad (6)$$

where the factor of 14 accounts for the fourteen point-cusp-like loss channels, n is taken as $n_e$, $(k_B T/m_T)^{1/2}$ is the characteristic ion thermal speed with $m_T$ the tritium ion mass, $2k_B T$ is the assumed energy carried by each escaping ion–electron pair, following the power loss model of Ref. 8, and $\langle L^* \rangle$ is the loss-channel radius, with the gyroradii evaluated at the same thermal speeds (Section II). The actual energy distribution of the escaping plasma and the applicability of this approximation will be investigated in future experiments. For the reference design, $\langle L^* \rangle$ ≈ 0.38 mm, and the cusp exhaust and bremsstrahlung losses are 1.4 MW and 4.0 MW. Other losses, such as cyclotron radiation in the largely field-free plasma, are small, and the 3.5 MeV alpha particles are assumed to escape promptly without heating the target.

The plasma target is driven by a 120 keV $D^+$ ion beam injected through the cusp openings at 10 MW (83 A) using an inwardly converging magnetic field profile with field-aligned ion-beam injection. The beam ions slow down classically on electrons and ions [17,25], with the beam energy governed by $dE/dt = -(2E/\tau_s)[1 + (E_c/E)^{3/2}]$, where $\tau_s$ is the slowing-down time and $E_c$ the critical energy below which drag on ions dominates. For the reference design, $\tau_s$ = 0.18 ms and $E_c$ = 8.8 keV (Table II), so beam ions deposit most of their energy in electrons above $E_c$.

Without a suppressor, beam ions cross the plasma many times ($L/v \approx 0.15$ μs, where $L = 0.5$ m is the characteristic plasma dimension) before escaping through the cusps. As a preliminary approximation, the beam-ion population is assumed to be approximately isotropic, with each cusp represented by a geometric loss aperture of radius equal to the characteristic beam-ion gyroradius. The Knudsen effusion model then gives the following estimate of the beam-ion loss time:

$$\tau_0 = \frac{4V}{v \, N \, \pi \rho_b^2} \text{ and } \rho_b = \frac{m_b v}{\sqrt{2} e B} \qquad (7)$$

where $\tau_0$ is the beam-ion loss time without suppressors, $v$ is the beam-ion speed, $N = 14$ is the number of cusp loss channels, $\rho_b$ is the characteristic beam-ion gyroradius, and $m_b$ is the beam-ion mass. For the reference design, $\rho_b = 2.5$ cm and $\tau_0 \approx 5.4$ μs at 120 keV, far shorter than $\tau_s \approx 0.18$ ms. The suppressor lengthens this time to $\tau_c = G\tau_0$, and because $\tau_0 \propto E^{-3/2}$, confinement improves as the ions slow down. The plugging factor G is taken to be independent of beam-ion energy in the present parametric study.

The number of D–T reactions per injected ion is obtained by integrating along the slowing-down trajectory, weighted by the probability that the ion is still confined:

$$Y = \int_0^{t_{th}} P(t) \, n_T \, \sigma_{DT}(E) \, v(E) \, dt, \qquad \frac{dP}{dt} = -\frac{P}{\tau_c(E)} \qquad (8)$$

where $P(t)$ is the survival probability, $t_{th}$ is the time at which the beam-ion energy decreases to approximately $3 \, k_B T$, below which the beam-target fusion contribution is negligible, and $\sigma_{DT}$ is the Bosch–Hale cross section [26] at the center-of-mass energy (0.6E for D on T). The neutron source rate is $S_n = Y P_b / E_b$, where $P_b$ is the injected ion-beam power. The fusion gain based on total injected plasma heating is $Q = 17.6 \text{ MeV} \times Y/(E_b + E_{aux})$. Here, $E_{aux} = (P_{aux}/P_b)E_b$ is the auxiliary heating energy per injected beam ion, where $P_{aux}$ is the additional injected heating power required to sustain the target plasma. This definition accounts for total injected plasma heating but excludes coil power and other facility power requirements.

The deposited beam power is obtained by integrating the classical slowing-down power weighted by the survival probability. When beam energy deposition is insufficient to balance bremsstrahlung and thermal cusp losses, additional heating is required, for example by field-aligned electron-beam injection along converging magnetic field lines [8]. Full deposition of the auxiliary heating power is assumed.

The incident beam-ion encounter current per cusp is estimated by integrating the survival probability times the unsuppressed encounter rate $1/\tau_0(E)$ over the slowing-down trajectory, multiplying by the injected beam current, and dividing by the number of cusps. This counts incident encounters, including repeated encounters by reflected ions. Tables II and III and Fig. 7 summarize the estimated beam-driven neutron source performance for the reference design based on the models and assumptions above.

| Parameter | Reference design |
| --- | --- |
| Cube side, volume, surface area | 0.5 m, 0.125 $m^3$, 1.5 $m^2$ |
| Field at boundary | 2.0 T |
| Temperature $k_BT$ | 600 eV |
| Electron / tritium density ($10^{21}$ $m^{-3}$) | 8.4 / 7.6 |
| Bremsstrahlung, thermal cusp loss | 4.0 MW, 1.4 MW |
| Hybrid gyroradius $\rho_h$ | 0.25 mm |
| Ion beam power (current) | 10 MW (83 A) at 120 keV |
| Slowing-down time, critical energy | 0.18 ms, 8.8 keV |
| Beam-ion gyroradius $\rho_b$ at 120 keV | 2.5 cm |
| Bare fast-ion confinement time $\tau_0$ at 120 keV | 5.4 μs |
| Copper coils: MA-turns per coil, current density (copper / winding average), copper fill factor, total power | 1.26 MA-turns, 82 / 43 A/$mm^2$, 52%, 12 MW |

**Table II.** Parameters of the reference design (0.5 m cube; 95% T, 5% D, Li impurity with Zeff = 1.1; 120 keV $D^+$ beam injected through the cusp openings).

| | G = 1 | G = 5 | G = 10 | G = 20 |
| --- | --- | --- | --- | --- |
| Fast-ion confinement time at 120 keV (μs) | 5.4 | 27 | 54 | 108 |
| Neutron output (n/s) | $3.9 \times 10^{16}$ | $1.6 \times 10^{17}$ | $2.3 \times 10^{17}$ | $2.8 \times 10^{17}$ |
| Fusion gain Q | 0.007 | 0.04 | 0.07 | 0.08 |
| Beam power deposited / lost at cusps (MW) | 0.6 / 9.4 | 3.4 / 6.6 | 5.5 / 4.5 | 7.3 / 2.7 |
| Additional heating required (MW) | 4.8 | 2.1 | 0 | 0 (1.8 surplus) |
| Total injected plasma heating power (MW) | 14.8 | 12.1 | 10.0 | 10.0 |
| Average neutron flux at plasma surface, n $cm^{-2}$ $s^{-1}$ (wall loading, MW/$m^2$) | $2.6 \times 10^{12}$ (0.06) | $1.1 \times 10^{13}$ (0.25) | $1.5 \times 10^{13}$ (0.34) | $1.8 \times 10^{13}$ (0.42) |
| Incident beam-ion encounter current per cusp (A) | 6 | 26 | 39 | 48 |

**Table III.** Estimated performance of the reference design for plugging factors G = 5, 10, and 20, compared with the unsuppressed case (G = 1). All results are evaluated at the prescribed target temperature of 600 eV; a heating surplus indicates that operating parameters or losses would need to be adjusted for steady-state power balance.

The suppressor enhances neutron production and improves the target plasma power balance. At G = 10, neutron output increases by a factor of 5.9 to $2.3 \times 10^{17}$ n/s, and the deposited beam power approximately balances target losses at 600 eV without auxiliary heating, compared with 4.8 MW of additional heating at $G = 1$. At $G = 20$, deposited power exceeds the estimated losses by about 1.8 MW. Comparison with the no-cusp-loss limit in Fig. 7(a) shows that $G = 5$ provides approximately half of the maximum calculated neutron yield, while $G = 10–20$ provides 68–82%. The diminishing returns at higher G reflect the increasing importance of classical slowing down relative to cusp losses.

If the attainable plugging factor is lower, the same device could operate at reduced magnetic field and temperature. At 1.65 T and 350 eV with $G = 5$, beam deposition is sufficient to cover the estimated thermal losses, yielding about $1.0 \times 10^{17}$ n/s and a neutron wall loading of 0.15 $MW/m^2$. Auxiliary heating provides a margin if thermal cusp losses exceed the scaling of Eq. (6) [8,22]. A twofold increase in the thermal cusp loss would increase the target heating requirement by approximately 1.4 MW at 2.0 T and 0.6 MW at 1.65 T.

In the preliminary design, six water-cooled copper coils have a bore radius of 6.5 cm, an axial winding depth of 16 cm, and an outer radius of 25 cm, with the coil front positioned $2\rho_\beta$ (5 cm) behind the plasma boundary. Earlier picket-fence simulations [22] indicate that the magnetic field immediately outside the high-$\beta$ boundary can exceed the vacuum field at the corresponding location by roughly 20–30%. To account approximately for this effect, the vacuum field at the boundary location is taken as 0.85 B, while the applicability to the three-dimensional six-coil geometry requires further investigation. At $B = 2.0$ T, the copper current density is approximately 82 $A/mm^2$ (43 $A/mm^2$ averaged over the winding with a copper fill factor of 52%), giving a total coil power of about 12 MW and volumetric heating in the copper of approximately 130 $W/cm^3$. Water-cooled resistive magnets operating above 30 MW and 40 T have been demonstrated [27], although detailed cooling and structural design remain to be evaluated.

The same device could provide a reduced-power experimental configuration. At 0.9 T and 400 eV, with a 1 MW, 90 keV beam and $G = 20$, the estimated neutron output is $6 \times 10^{15}$ n/s, sixteen times the unsuppressed value, with approximately 0.8 MW of auxiliary heating and 2.5 MW of coil power. The incident beam-ion encounter current of about 15 A per cusp and strong dependence of neutron output on G make this configuration attractive for investigating suppressor performance and current-dependent effects.

In practice, suppressors are required at all 14 cusps, since an unprotected channel carrying a fraction of the unsuppressed loss limits the overall plugging factor. Each suppressor consists of a grounded inner electrode of radius $R_1$ bounding the central thermal plasma exhaust channel and a high-voltage electrode biased at about 132 kV for the reference design (1.1 $E_b/e$) (Section III). The field of 1–2 T in the bore, largely transverse to the gap between the electrodes, could provide magnetic insulation against electron flow for gaps above about 1 mm under idealized magnetic-insulation conditions [28]. An insulation step of a few millimeters merits investigation, although voltage holdoff must be established experimentally.

The requirements on $R_1$, the space charge of the energetic ions, and the basis for G = 5–20 are discussed in Section VI. Depending on the neutron output, insulators and electrodes will require periodic replacement, which may be facilitated by non-cryogenic operation, non-interlocking coils, and replaceable components.

A beam-driven neutron source with an electrostatically plugged cusp target was proposed earlier [9], but there the applied potential confines the thermal target plasma and beam-ion loss is not addressed. Compared with the accelerator-based IFMIF-DONES facility, designed to provide about $5 \times 10^{14}$ n $cm^{-2}$ $s^{-1}$ in a volume of about 0.3 L [29], the Polywell source considered here would provide a lower average neutron flux at the plasma surface but a predominantly 14 MeV D–T neutron source distributed over a plasma surface of about 1.5 $m^2$. This configuration could be attractive for larger-area component, blanket, and integral neutronics tests, subject to the development of appropriate irradiation and nuclear systems. The assumptions on which these estimates depend are discussed in Section VI.

## VI. Discussion and Summary

We have proposed a method for selective electrostatic control of energetic ions in a dense plasma by exploiting their natural spatial separation from the thermal plasma exhaust at the high-β cusp boundary. Unlike conventional electrostatic plugging, which applies electric fields within the thermal plasma loss flow, the proposed annular suppressor is designed to reflect energetic ions outside the collimated thermal plasma exhaust.

This approach seeks to circumvent Debye shielding through spatial separation rather than by reducing the confined plasma density. Its feasibility therefore depends on the electron population accessible to the reflection region and on maintaining a central exhaust channel with minimal applied electric field.

The test-particle calculations illustrate the reflection mechanism under prescribed field conditions. For the nominal suppressor configuration, 63 of 81 selected loss-bound trajectories were returned toward the plasma interior, while 12 were intercepted and 6 transmitted. Two geometrical considerations favor the intended application: the ratio of maximum beam-ion gyroradius to hybrid gyroradius increases from about 9 in the calculations to 140 in the reference design, and the angular fraction for transmission may scale quadratically rather than linearly with acceptance angle in a three-dimensional point-cusp geometry. Neither consideration establishes a quantitative energetic-ion loss rate.

The parametric study in Section V illustrates the technological significance of improved energetic-ion confinement. For the reference design, G = 10 gives a neutron output of $2.3 \times 10^{17}$ n/s and a surface wall loading of approximately 0.34 MW/$m^2$, with 10 MW of ion-beam power and no auxiliary plasma heating under the assumed loss scaling. Even G = 5 could provide a beam-sustained target at reduced magnetic field and temperature. If these physics assumptions are validated, a compact Polywell neutron source could occupy an intermediate position between high-flux, small-volume accelerator sources and large integrated fusion facilities. Conventional water-cooled copper magnets and direct ion-beam injection without a neutralization stage offer potential technological advantages, while the useful irradiation area and spectrum depend on the surrounding nuclear systems.

A central requirement is that the reflection region contain sufficiently little thermal plasma to maintain the applied potential, while magnetically connected residual plasma establishes the virtual ground. The grounded electrode radius $R_1$ must therefore be selected relative to the transverse exhaust density profile. For the reference design, opening radii of $5–15\rho_h$ (1.3–3.8 mm) merit investigation. Within the geometric aperture model of Eq. (7), the transmission-only plugging factor is $G_{geom} = (\rho_b/R_1)^2$, giving approximately 400 and 45 at the injection energy for $R_1 = 5\rho_h$ and $15\rho_h$, respectively. These estimates indicate geometrical margin rather than attainable G, since interception and other losses are excluded and the beam-ion gyroradius decreases during slowing down. A preliminary design target is a local residual thermal plasma density of order $10^{16}–10^{17}$ $m^{-3}$ or lower in the reflection region. Figure 2 illustrates spatial separation but does not resolve densities at this level. Rapid outward transport at approximately the ion sound speed [8] may limit transverse spreading, although perpendicular transport and boundary stability remain to be investigated. Measurements of the local exhaust density profile and potential distribution are therefore essential.

For the reference design at G = 10–20, the estimated incident beam-ion encounter current is 39–48 A per cusp. An illustrative estimate using incident and reflected currents, a characteristic area of $\pi\rho_\beta^2$, and the injection velocity gives an energetic-ion density of order $8 \times 10^{16}$ $m^{-3}$ in the reflection region. The local energetic-ion density near electrostatic turning points may differ because of ion deceleration and orbit geometry. Although uncompensated positive space charge contributes to the reflecting potential, its effects on beam injection, reflection, and interception require self-consistent evaluation. Electron access along magnetic field lines, secondary emission, and ionization may lead to electron accumulation and shielding. Electrode design must address electron transport and high-voltage insulation [28].

The plugging factors G = 5–20 are illustrative parameters rather than predictions. In the independent-encounter interpretation of Eq. (7), they correspond to loss probabilities ranging from 20% to 5% per encounter with the nominal unsuppressed aperture. In practice, G may depend on beam-ion energy, orbit history, transmission, interception, scattering, charge exchange, and collective effects. Figure 7 nevertheless indicates that useful performance may be achieved without near-perfect energetic-ion reflection.

Independent of the suppressor, a major uncertainty is whether a warm, dense high-$\beta$ target plasma can be sustained with the thermal cusp loss scaling of Eq. (6), which combines results from earlier kinetic simulations [8,22]. Additional electron-beam heating might strengthen the boundary electric field beyond its ambipolar value and reduce thermal cusp losses, as conjectured in Ref. 8, though this possibility is not included in the present estimates. Thermal plasma confinement and energetic-ion loss suppression are distinct physics requirements. The proposed beam-driven neutron source does not rely on a deep electrostatic potential well in the confined plasma.

Initial experiments could characterize the thermal exhaust and potential distribution in a pulsed high-$\beta$ plasma, followed by measurements of energetic-ion reflection and interception at low beam current. A reduced-power configuration such as that described in Section V could subsequently investigate beam-target neutron production and current-dependent effects, initially using deuterium, while the D–D operating point would require separate evaluation. Guided by these measurements, three-dimensional self-consistent simulations could address exhaust collimation, boundary stability, virtual-ground formation [12,13], energetic-ion reflection and interception, and space charge. Successful suppressor operation should increase neutron yield and beam energy deposition while reducing escaping energetic-ion current as the applied bias approaches the relevant kinetic energy per charge, with minimal perturbation of the thermal exhaust. Beam injection through the central opening and escape of energetic fusion products should also be examined.

In summary, the natural spatial separation of energetic ions and thermal plasma at the high-$\beta$ cusp boundary offers a route to selective electrostatic control in a dense plasma, a capability long sought in electrostatic confinement but limited by Debye shielding. Test-particle calculations illustrate the reflection mechanism, while parametric neutron source studies indicate its potential technological significance. Establishing the required electrostatic potential distribution in the presence of thermal plasma and energetic ions and determining the achievable plugging factor in three dimensions are the key objectives for future experiments and self-consistent simulations.

**Funding**:

The funding for this work was provided by the internal corporate research and development program of Energy/Matter Conversion Corporation (EMC2).

**Competing Interests**:

The author serves as CEO and CTO of Energy/Matter Conversion Corporation (EMC2), which has filed patent applications related to the technology described in this manuscript.

**Data Availability:** The data supporting the findings of this study are available from the corresponding author upon reasonable request, subject to applicable intellectual property and licensing restrictions.

# Figures

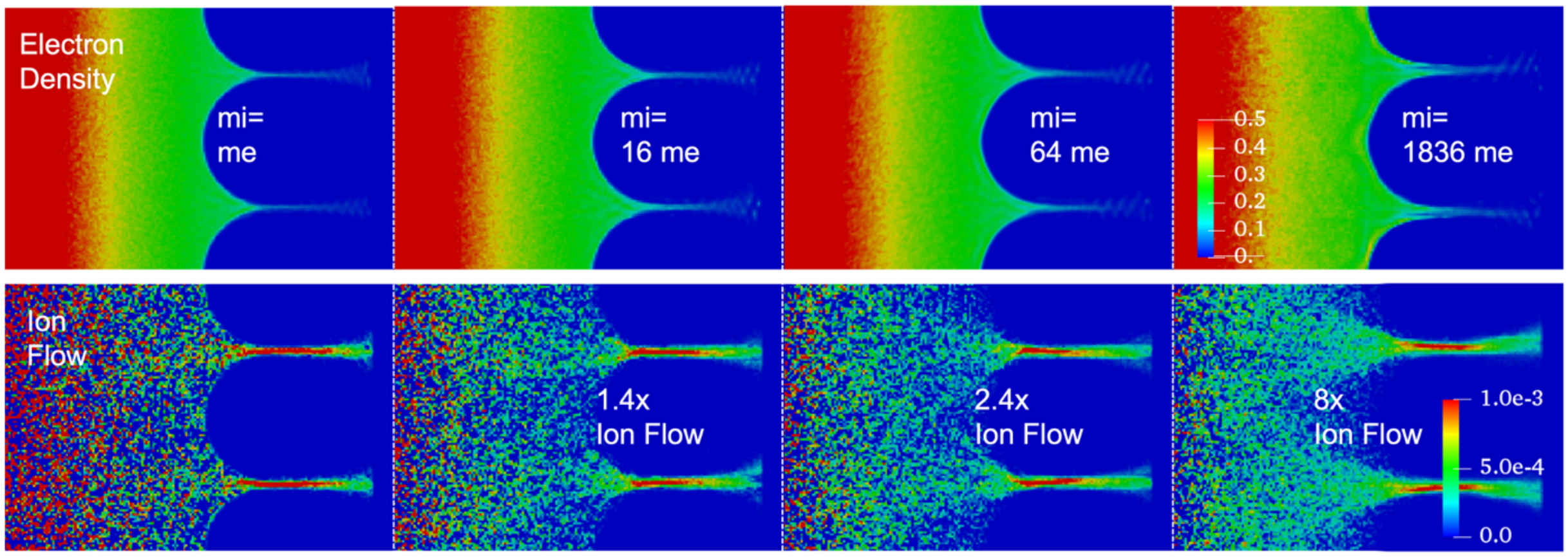

**Fig. 1**. Spatial distributions of electron density (upper row) and ion flow (lower row) in a high-β magnetic picket-fence configuration for four ion-to-electron mass ratios, $m_i/m_e = 1$, 16, 64, and 1836, adapted from Ref. 22 under a CC BY 4.0 license. The ion flow distributions in the lower panels are multiplied by the indicated factors to compensate for the decrease in ion flow with increasing ion mass. Despite the substantial increase in the relative ion gyroradius, the thermal plasma exhaust remains concentrated within narrow channels at the cusp openings.

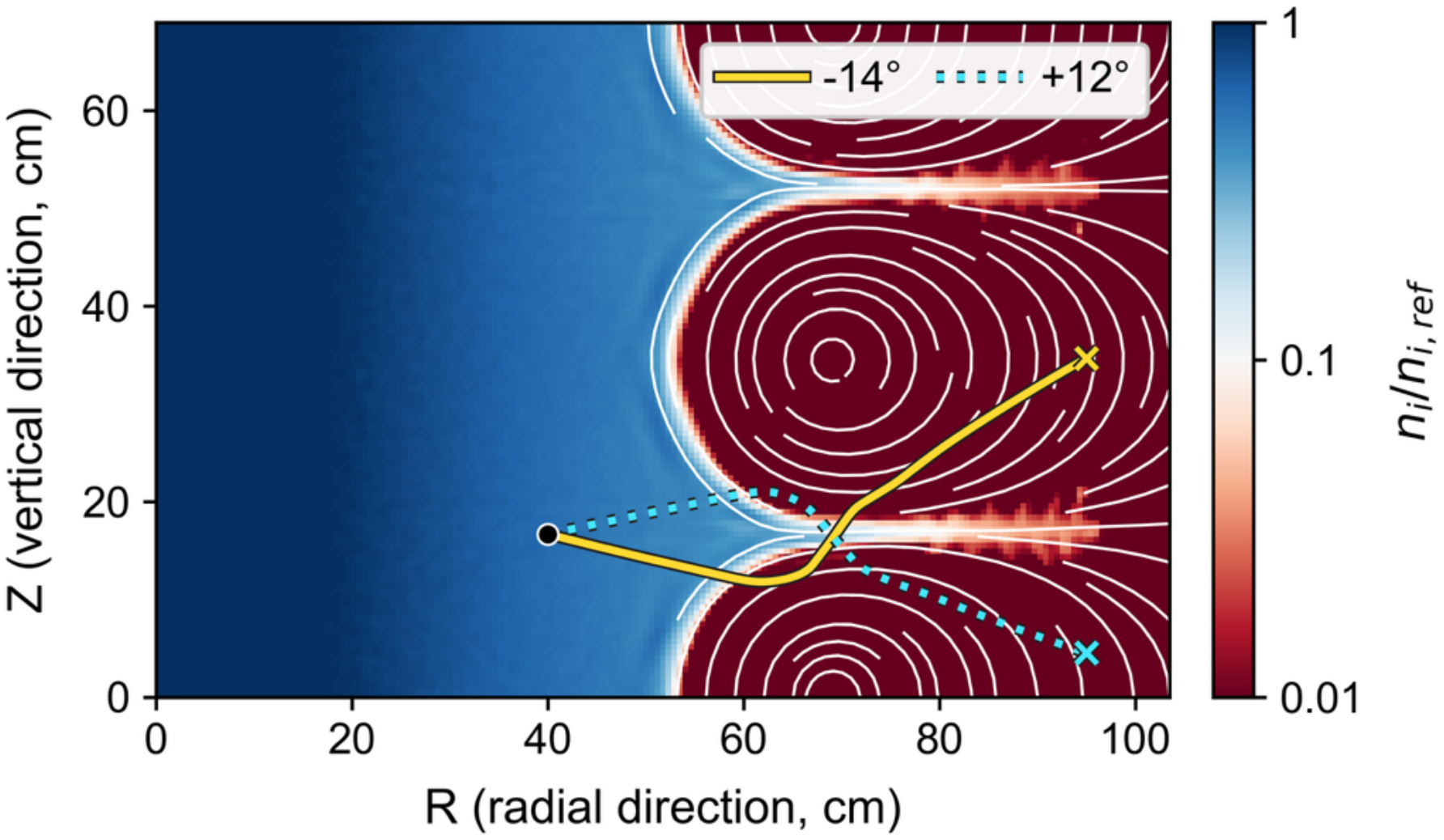

**Fig. 2**. Illustration of spatial separation between thermal plasma exhaust and energetic-ion loss trajectories in a high-β magnetic cusp. The logarithmic color map shows the normalized thermal ion density, with the reference density averaged over $0 \leq R \leq 40$ cm. The white lines represent magnetic field lines. The yellow solid and cyan dotted curves show two energetic-ion trajectories with initial launch angles of −14° and +12°, respectively, calculated using both the magnetic and electric fields (smoothed with a 0.3 cm Gaussian filter) obtained from the PIC simulation. The energetic-ion kinetic energy is chosen such that $E_b/k_BT = 40$, corresponding to a $He^+$ ion energy of $E_b = 2.94$ MeV.

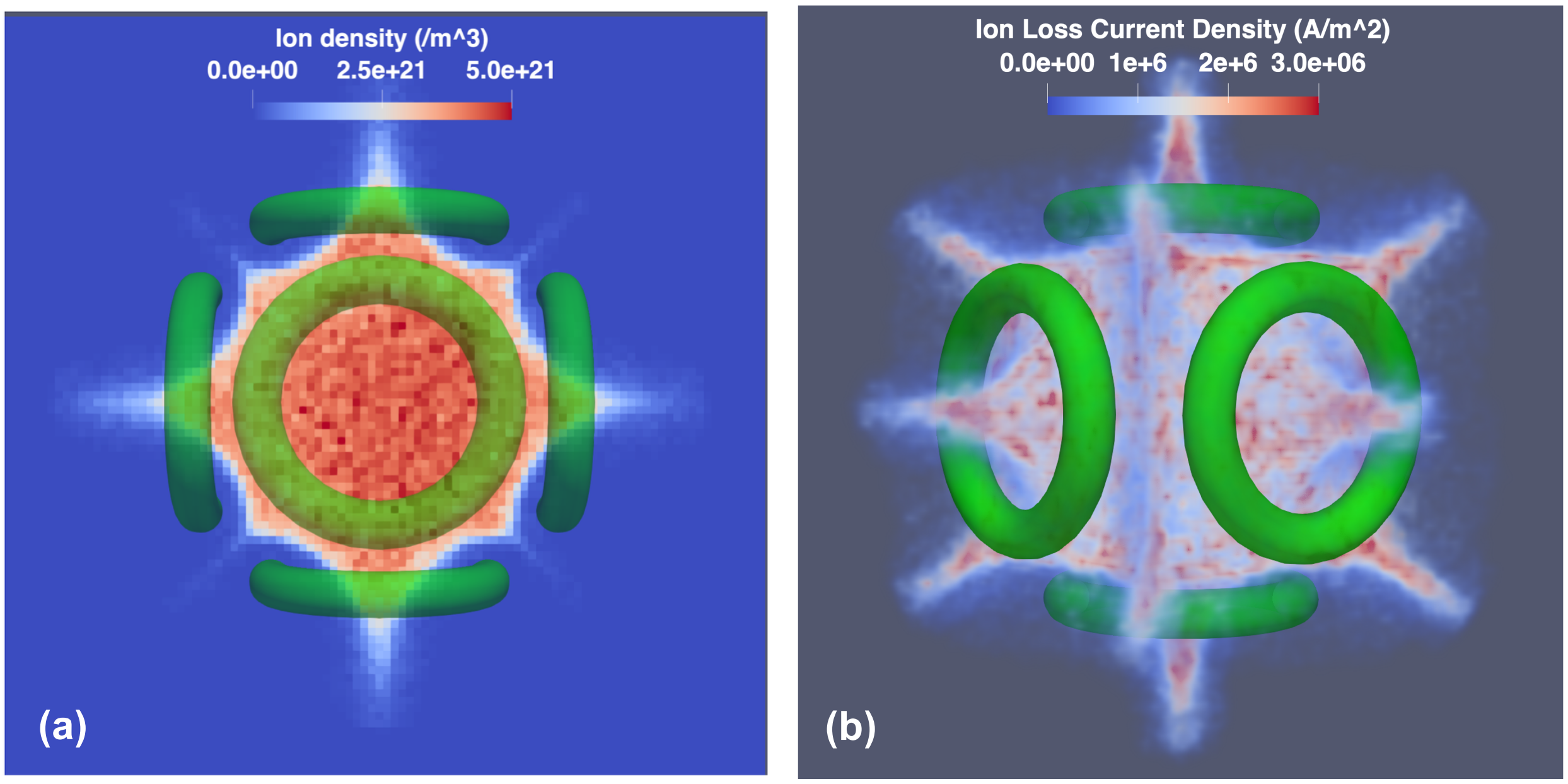

**Fig. 3**. Spatial distributions of **(a)** ion density and **(b)** ion loss current density obtained from three-dimensional PIC simulations of a six-coil high-β magnetic cusp configuration with an ion-to-electron mass ratio of unity, adapted from Ref. 8 *(J. Park et al., J. Fusion Energy 45, 25 (2026)), © The Author(s), under exclusive licence to Springer Science+Business Media, LLC, part of Springer Nature 2026.* The plasma losses are concentrated in localized, point-cusp-like regions associated with the face centers and vertices of the cubic magnetic configuration.

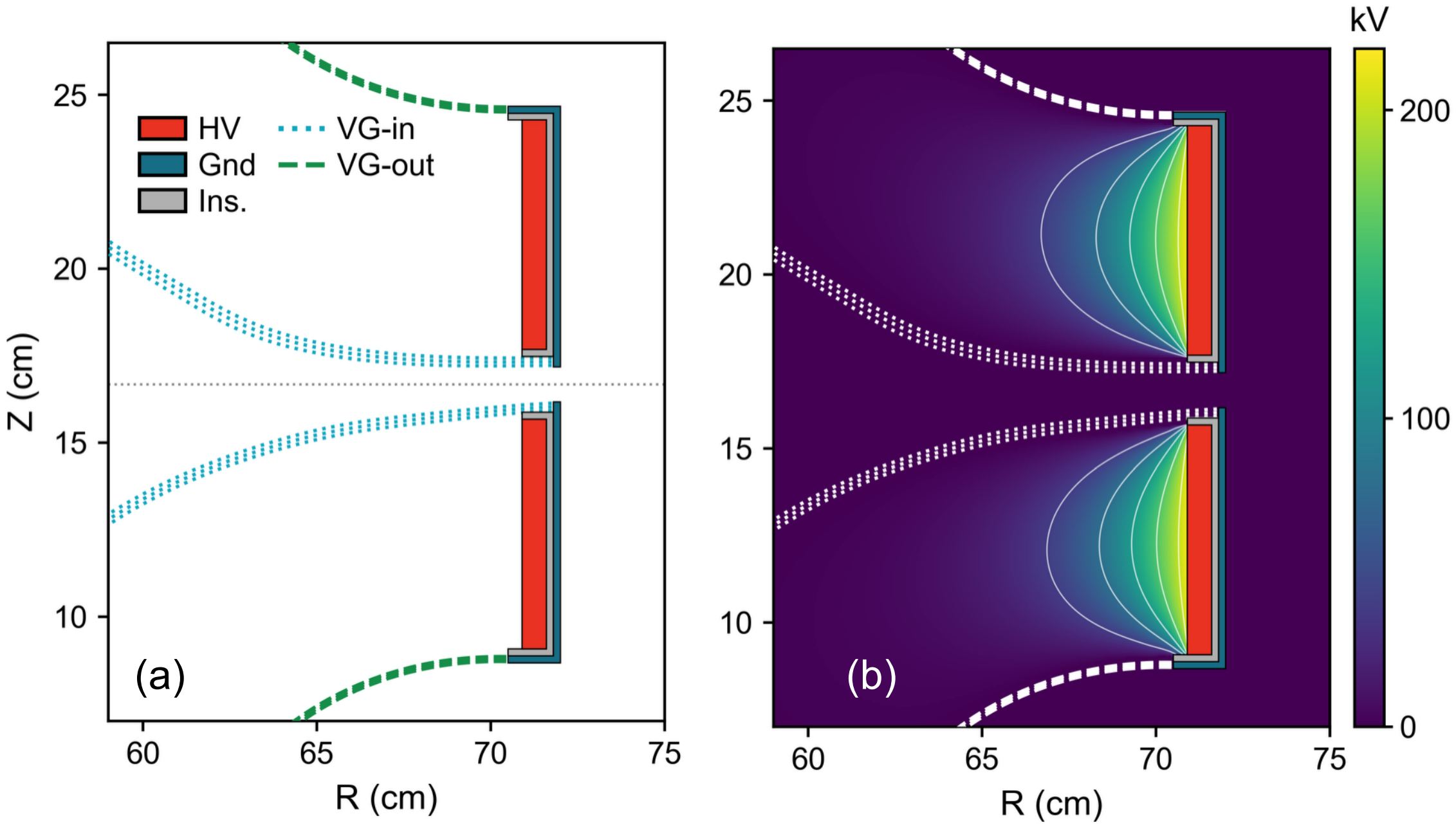

**Fig. 4**. Cross-sectional configuration of the proposed electric ion loss suppressor used in the axisymmetric test-particle calculations. **(a)** Cross-sectional view of the high-voltage electrode (HV in red), grounded electrode structure (Gnd in dark green), dielectric insulating material (Ins), and magnetic field lines traced from the inner and outer edges of the grounded structure, used to define the assumed virtual-ground regions (VG-in and VG-out). The dotted horizontal line marks the axis of the exhaust channel. The high-voltage electrode is biased at +220 kV relative to the grounded electrode structure. The central opening of 1 cm width is provided for thermal plasma exhaust. **(b)** Calculated electrostatic potential distribution obtained by solving the electrostatic equation, $\nabla \cdot (\varepsilon \nabla \varphi) = 0$, with the prescribed electrode potentials and virtual-ground boundary conditions.

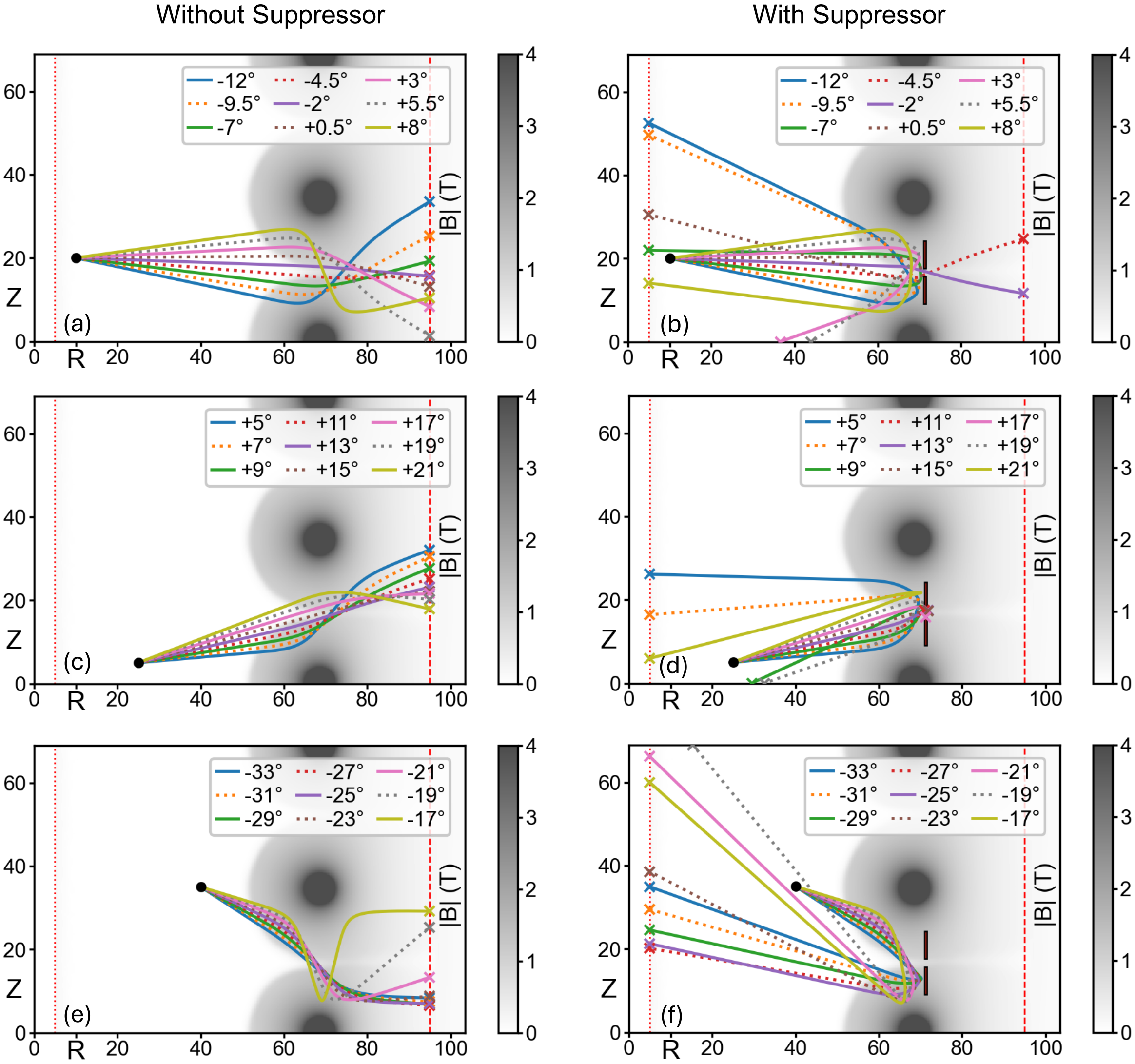

**Fig. 5**. Representative trajectories of 200 keV $He^+$ ions calculated without (left column) and with (right column) the electric ion loss suppressor. The three sets of trajectories illustrate energetic-ion motion for different initial radial and axial positions within the confined plasma: **(a, b)** $(R, Z) = (10, 20)$ cm, **(c, d)** $(25, 5)$ cm, and **(e, f)** $(40, 35)$ cm. Nine launch angles are examined at each initial position, indicated by a black circle. The colored crosses mark the termination points of the calculated trajectories. The red dashed line at $R = 95$ cm marks the escape boundary, the dotted line near $R = 5$ cm marks the inner boundary for reflected trajectories, and the vertical bar indicates the suppressor. The grayscale background represents the magnetic field magnitude. The high-voltage electrode is biased at +220 kV, with a central opening width of 1 cm. The radial and axial coordinates are given in cm.

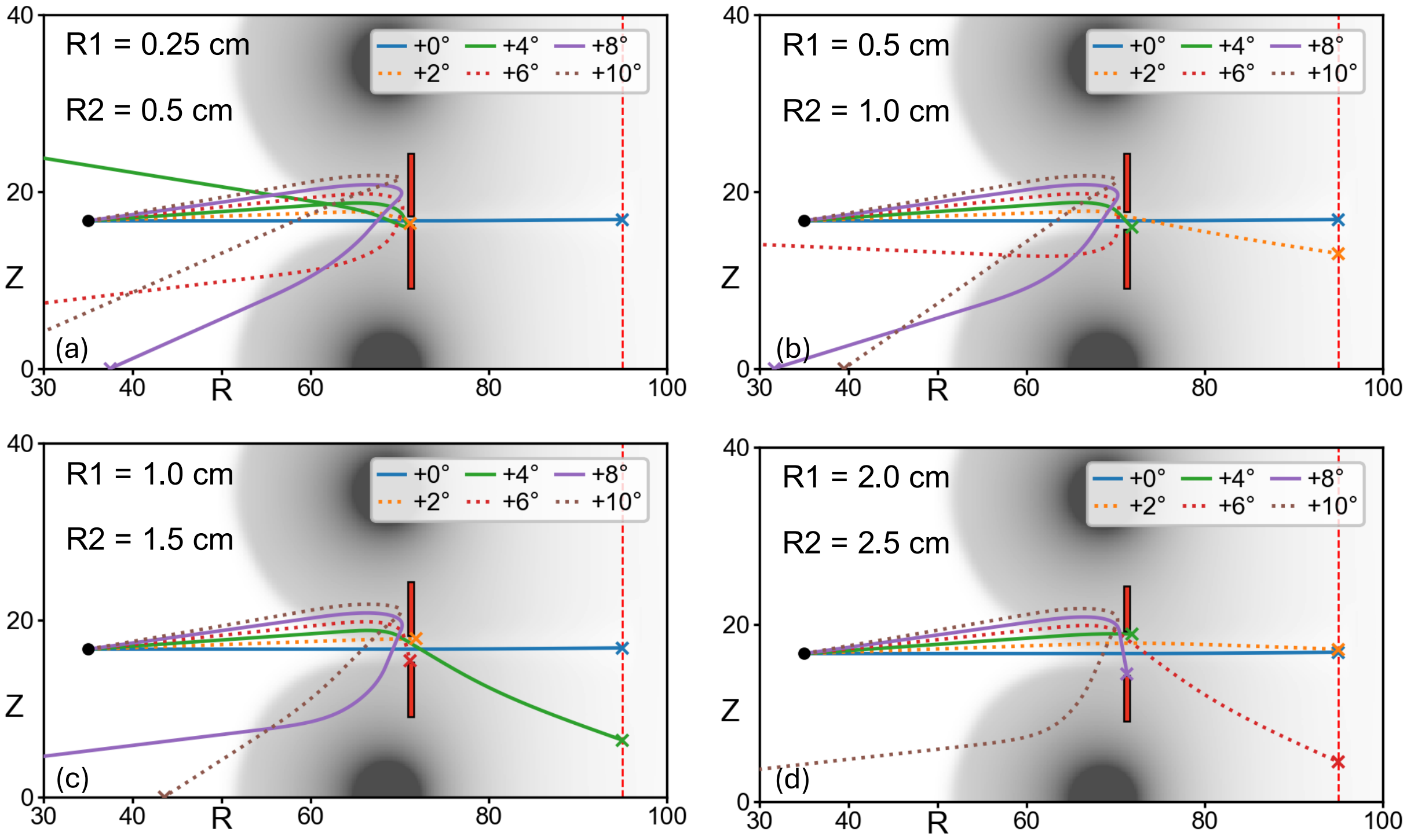

**Fig. 6**. Calculated trajectories of 200 keV $He^+$ ions for four central opening geometries of the electric ion loss suppressor with a high-voltage electrode bias of +220 kV: **(a)** $(R_1, R_2) = (0.25, 0.5)$ cm, **(b)** (0.5, 1.0) cm, **(c)** (1.0, 1.5) cm, and **(d)** (2.0, 2.5) cm, where $R_1$ and $R_2$ are the inner radii of the grounded and high-voltage electrodes, respectively. Six launch angles from 0° to 10° relative to the outward radial direction are examined for ions launched from R = 35 cm on the cusp exhaust axis. The insulator thickness is 0.2 cm. The grayscale background represents the same magnetic field distribution and scale as in Fig. 5. The radial and axial coordinates are given in cm.

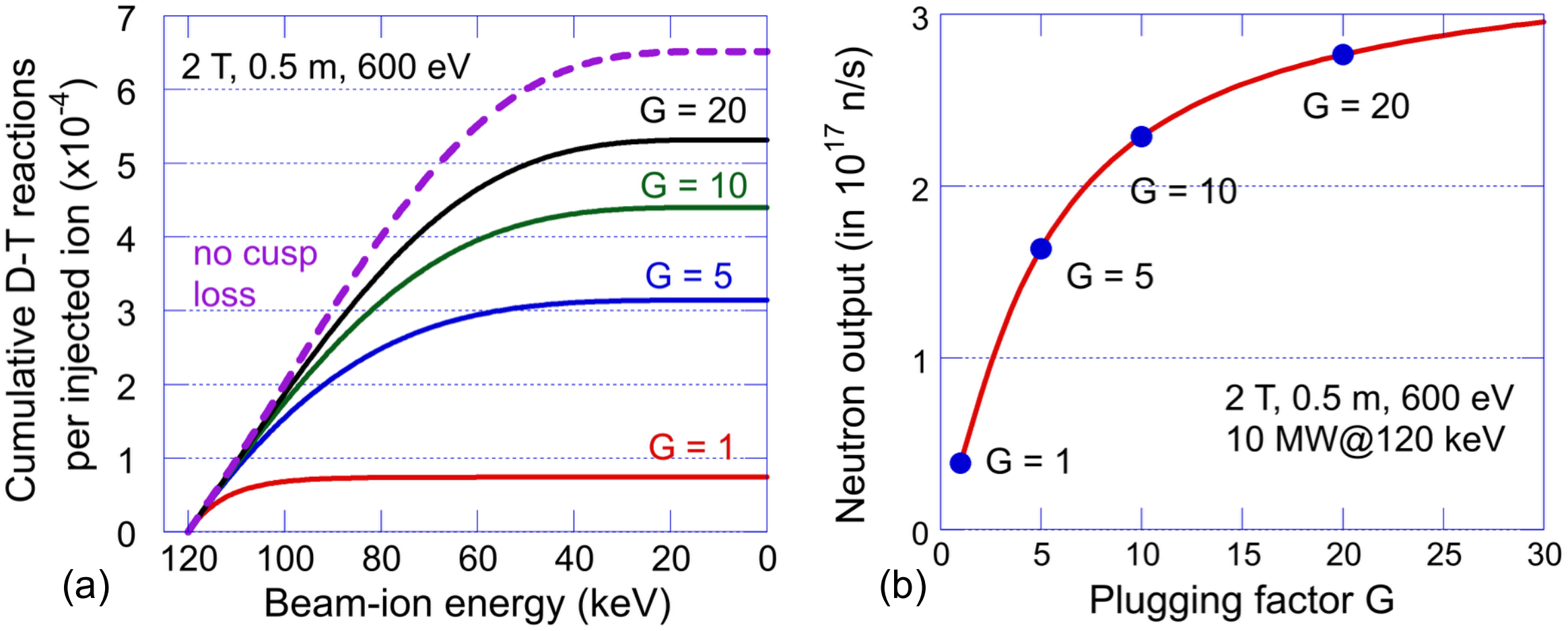

**Fig. 7. (a)** Cumulative D–T reactions per injected 120 keV $D^+$ ion as a function of beam-ion energy during slowing down for the reference design (2 T, 0.5 m, 600 eV, 10 MW), for plugging factors G = 1, 5, 10, and 20; the dashed curve is the limit without energetic-ion cusp losses, retaining classical slowing down. **(b)** Neutron output in units of $10^{17}$ n/s as a function of G; the dots mark G = 1, 5, 10, and 20 (Table III).